\documentclass[aps,prb,reprint,superscriptaddress,amsmath,amssymb]{revtex4-2}
\usepackage{graphicx,bm,xcolor}
\newcommand{\figfourcaption}{Pressure dependence at 295~K. (a) First-shell $\sigma^2$ from the local-$R$ (filled) and EOS-fixed (open, offset by 0.4~GPa) fits; open diamonds: second bcc sub-shell (6 neighbors); stars: MACE-MPA-0 molecular dynamics with quantum correction, scaled by a single factor $\lambda_\mathrm{MD}=0.71$ fixed at 2.1~GPa. Grey bands: transition regions. (b) First-shell Einstein temperature versus lattice volume (volume decreasing to the right) with linear fits of $\ln\theta_E$ versus $\ln V$ giving the bond Gr\"uneisen parameters; star: ambient-pressure Einstein fit of run~1. (c) Deviation of the EXAFS mean first-shell distance from the XRD lattice value (symbols, left axis) and intercept $\ln N_s/N_r$ of the ratio-method amplitude analysis within each phase (crosses, right axis). (d) First-shell distance distributions from MACE-MPA-0 MD at the six simulated state points (area-normalized below 3.6~\AA).}
\newcommand{\mdresultsparagraph}{The Mendelev--Ackland EAM potential describes $\alpha$-Zr reasonably well (Fig.~\ref{fig:T}) but cannot be used beyond it: at the experimental volumes both $\omega$ and $\beta$ have imaginary phonons, and in Monte Carlo they collapse towards close-packed configurations (SM). The universal MACE-MPA-0 potential, by contrast, gives the correct $\omega$ axial ratio (0.62), favors $\omega$ over $\alpha$ above $\approx$10~GPa, and keeps all six simulated structures intact in 2-ps MD runs at 295~K, with no atom displaced by more than 0.8~\AA\ from its site [Fig.~\ref{fig:P}(d)]. After one scaling factor fixed at 2.1~GPa ($\lambda_\mathrm{MD}=0.71$, smaller than the harmonic correction because MD samples the full anharmonic surface), the simulation gives the right magnitude of $\sigma^2$ in all phases [stars in Fig.~\ref{fig:P}(a)], and the bcc second-shell MSRD is again much larger than the first (ratio 2.4--2.9, against 1.4--1.7 measured). The comparison of pressure trends is more instructive. In $\alpha$-Zr phase, harmonic MACE phonons predict a 22\% \emph{decrease} of $\sigma_1^2$ from 2.1 to 9.7~GPa, followed by a weak long-wavelength shear instability and a 20\% softening of the zone-boundary TA(M) and TA(H) modes at the volume of 13.8~GPa; anharmonic MD gives instead a 7\% \emph{increase} of $\sigma_1^2$ between 2.1 and 13.8~GPa and a 35\% increase of the 4.4~\AA\ shell. The potential thus captures the sign of the anomaly, but only one fifth of its magnitude (+40\% measured), as expected for a perfect crystal that cannot develop the heterogeneous precursor discussed below. In $\omega$-Zr phase, MD gives normal stiffening ($-10$\% from 20.4 to 31.6~GPa) whereas the data show a slight softening. This is consistent with the static enthalpies of MACE-MPA-0, which keep $\omega$ below $\beta$ up to 50~GPa (SM Fig.~S2), i.e., the potential lacks the driving force of the $\omega\rightarrow\beta$ transition. In $\beta$-Zr phase, MD reproduces the stiffening of the first shell ($-32$\% from 37 to 50~GPa, against $-21$\% measured).}
\begin{document}

\title{Bond-resolved lattice dynamics across the $\alpha\rightarrow\omega\rightarrow\beta$ structural transitions of zirconium probed by EXAFS}

\author{J. E. F. S. Rodrigues}
\email{rodrigues.joaoelias@esrf.fr}
\affiliation{European Synchrotron Radiation Facility (ESRF), 71 Avenue des Martyrs, 38000 Grenoble, France}
\author{T. Irifune}
\affiliation{Geodynamics Research Center (GRC), Ehime University, Matsuyama 790-8577, Japan}
\author{M. M. Ferrer}
\affiliation{European Synchrotron Radiation Facility (ESRF), 71 Avenue des Martyrs, 38000 Grenoble, France}
\affiliation{CCAF, PPGCEM/CDTec, Federal University of Pelotas, 96010-610, Pelotas, Rio Grande do Sul, Brazil}

\date{\today}

\begin{abstract}
The pressure-induced $\alpha$(hcp)$\rightarrow\omega\rightarrow\beta$(bcc) sequence of zirconium is well established from X-ray diffraction, which probes the average lattice. Here, we follow the local structure and bond-stretching dynamics of the Zr-Zr pairs across the whole sequence by Zr K-edge EXAFS, from 10 to 295 K at ambient pressure and from 2 to 50 GPa at 295 K in a neon-loaded diamond-anvil cell with nano-polycrystalline anvils. At ambient pressure, the first and second shells behave as correlated Einstein oscillators with $\theta_E$ = 195(2) and 149(7) K, respectively. Under compression, we anchor the EXAFS geometry to the X-ray equation of state and use the mean-square relative displacement $\sigma^2$ as a probe of the bond stiffness. Three regimes appear: (i) in $\alpha$-Zr, the bonds soften above $\approx$6 GPa; at 13.8 GPa, before $\omega$ is detectable, the mean first-shell bond is 2.3\% longer than the lattice predicts and the distance distribution is non-Gaussian, a local precursor of the martensitic transition; (ii) in $\omega$-Zr, the bond Einstein temperature is nearly pressure independent [$\gamma_E$ = -0.6(7)], far below the thermodynamic Gr\"uneisen parameter; (iii) in $\beta$-Zr, the bonds stiffen strongly [$\gamma_E$ = 1.8(7) for the 8 nearest and $\approx$3.5 for the 6 next-nearest neighbors]. An embedded-atom potential fails to stabilize $\omega$ and $\beta$, whereas the universal machine-learned potential MACE-MPA-0, after correction of its phonon softening, stabilizes all three phases, gives the right magnitude of $\sigma^2$ and the sign, but not the size, of the $\alpha$ softening, and misses the $\omega$ anomaly. These results give a bond-level picture of the phase sequence that diffraction alone does not resolve.
\end{abstract}

\maketitle

\section{Introduction}
Zirconium and the other group-IV metals transform under pressure from the hexagonal close-packed $\alpha$ phase to the hexagonal $\omega$ phase ($P6/mmm$, three atoms per cell) and then to the body-centered cubic $\beta$ phase~\cite{Sikka1982,Xia1990,Akahama1991}. In Zr at room temperature, the sequence measured by X-ray diffraction (XRD) under quasi-hydrostatic conditions is $\alpha\rightarrow\omega$ at 17(3)~GPa and $\omega\rightarrow\beta$ at 35~GPa, with volume drops of 1.5\% and 2\%~\cite{Anzellini2020}. The $\alpha\rightarrow\omega$ transition is martensitic, with a large hysteresis and an onset that depends strongly on purity, deviatoric stress and loading rate: the equilibrium boundary lies near 2--3~GPa~\cite{Zhang2005}, but under hydrostatic compression $\alpha$ survives metastably to 11--20~GPa~\cite{Dewaele2016,Anzellini2020}. $\beta$-Zr, unstable in the harmonic approximation at ambient pressure, is stabilized by anharmonic lattice vibrations at high temperature~\cite{Hellman2011} and by pressure at room temperature~\cite{Anzellini2020}.

These facts point to lattice dynamics as the key variable of the phase sequence. Yet the available high-pressure data are almost entirely structural, measuring lattice parameters and volumes. Dewaele \emph{et al.} used time-resolved X-ray absorption to follow the kinetics of the $\alpha\rightarrow\omega$ transition at the millisecond scale; their EXAFS analysis was restricted to phase fractions and first-shell distances over a short $k$ range~\cite{Dewaele2016}. Anzellini \emph{et al.} established the equation of state (EOS) of the three phases and computed the anharmonic phonons of $\beta$-Zr, but measured no vibrational property~\cite{Anzellini2020}.

EXAFS is sensitive to the distribution of instantaneous interatomic distances, and its Debye--Waller factor $\sigma^2$, the parallel mean-square relative displacement (MSRD) of a pair, is a direct measure of the effective stiffness of the bond~\cite{Dalba1997,Fornasini2015}. Combined with temperature and pressure, it yields bond-specific Einstein temperatures and bond Gr\"uneisen parameters, which are not accessible by diffraction. In this work, we use this capability to follow the Zr--Zr bonds across the full $\alpha\rightarrow\omega\rightarrow\beta$ sequence. We anchor the EXAFS geometry to the XRD EOS of Ref.~\cite{Anzellini2020} measured in the same pressure medium (neon), so that $\sigma^2$ and the local bond length can be compared directly with the average lattice. We also test two classes of interatomic potentials against the data.

\section{Methods}
\begin{figure*}[t]
\includegraphics[width=0.8\textwidth]{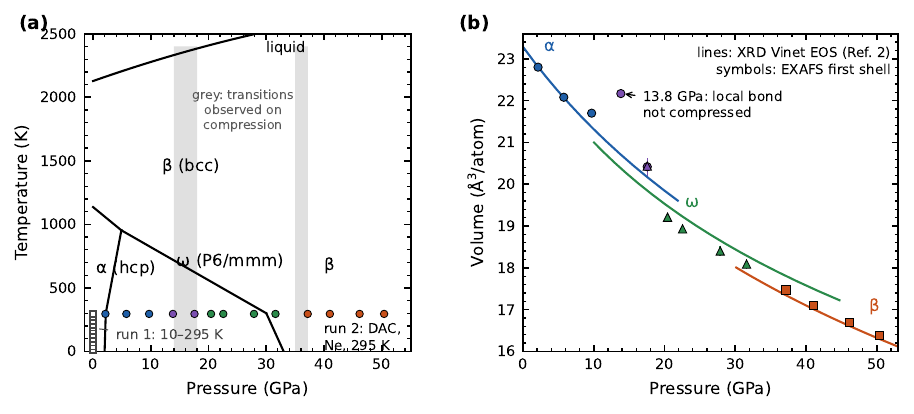}
\caption{(a) Schematic $P$--$T$ phase diagram of Zr (equilibrium boundaries after Refs.~\cite{Zhang2005,Anzellini2020}; grey bands: transitions observed on room-temperature compression~\cite{Anzellini2020}), with the two data sets of this work: run~1 (open squares, ambient pressure) and run~2 (circles, 295~K; colors: $\alpha$ blue, mixed $\alpha+\omega$ purple, $\omega$ green, $\beta$ orange). (b) Volume per atom: lines, XRD Rydberg--Vinet EOS of each phase measured in Ne~\cite{Anzellini2020}; symbols, local volume defined by the EXAFS mean first-shell distance (local-$R$ fit). At 17.6~GPa, the circle and the triangle are the $\alpha$ and $\omega$ components of the mixed point.}
\label{fig:pd}
\end{figure*}

Experiments were carried out at the BM23 beamline of the ESRF~\cite{Mathon2015,Rosa2024} in transmission at the Zr $K$ edge (17998~eV), with a Si(111) monochromator and Pt-coated mirrors at 3~mrad for harmonic rejection. Two runs were made (Fig.~\ref{fig:pd}a). \emph{Run 1} (ambient pressure, 10--270~K) used an unfocused beam of $0.5\times0.5$~mm$^2$, a liquid-He cryostat and three ionization chambers. A Zr reference foil at room temperature measured simultaneously provided an additional 295~K point. \emph{Run 2} (295~K, 2.1--50.4~GPa, 13 points) used the Kirkpatrick--Baez focused beam and a LeToullec membrane-driven diamond-anvil cell (mDAC)~\cite{Letoullec1988} with nano-polycrystalline diamond (NPD) anvils of 300~$\mu$m culets~\cite{Irifune2003}, which give glitch-free spectra. The sample, a 30--40~$\mu$m disk laser-cut from a foil of the same batch, was loaded with neon as pressure medium~\cite{Klotz2009} and a ruby sphere as pressure gauge~\cite{Mao1986}. Experimental details are given in the Supplemental Material (SM)~\cite{SM}.

Data were reduced and analyzed with Larch~\cite{Newville2013} and FEFF8L amplitudes and phases~\cite{Ankudinov1998,Rehr2000}. The temperature series was fitted simultaneously (11 spectra, $k=3$--17~\AA$^{-1}$, $R=2.0$--4.65~\AA) with free $\sigma^2(T)$ and, alternatively, with correlated Einstein models for the first shell and for the second shell plus multiple-scattering paths. The pressure series (13 spectra, $k=3$--14~\AA$^{-1}$, $R=2.0$--3.6~\AA) was fitted simultaneously with phase-specific FEFF models: hcp ($c/a=1.593$), $\omega$ with both inequivalent sites ($c/a=0.623$), and bcc. The FEFF geometry of each point was scaled to the volume given by the Rydberg--Vinet EOS~\cite{Vinet1987} of the corresponding phase measured in Ne~\cite{Anzellini2020}. Two variants were used: one with the geometry fixed to the EOS (``EOS-fixed''), and one in which the mean bond length is free (``local-$R$''). The difference between the two defines the local bond-length deviation $\delta R_\mathrm{loc}$. The phase fractions of the mixed-phase points were obtained by linear combination of end-member spectra. The cumulant ratio method~\cite{Dalba1997,Fornasini2015}, calibrated on FEFF model spectra, was used as a model-independent check. Each $\sigma^2$ measured at 295~K was converted into an effective Einstein temperature $\theta_E$, and a bond Gr\"uneisen parameter $\gamma_E=-\mathrm{d}\ln\theta_E/\mathrm{d}\ln V$ was obtained within each phase. Atomistic simulations used Metropolis Monte Carlo with the Mendelev--Ackland embedded-atom potential (EAM)~\cite{Mendelev2007} and Langevin molecular dynamics (MD) with the universal MACE-MPA-0 potential~\cite{Batatia2022,Batatia2023}, with harmonic quantum corrections from phonopy~\cite{Togo2015}. All procedures, tables and validation tests are in the SM~\cite{SM}.

\section{Results}
\subsection{Overview of the spectra}
\begin{figure*}[t]
\includegraphics[width=0.85\textwidth]{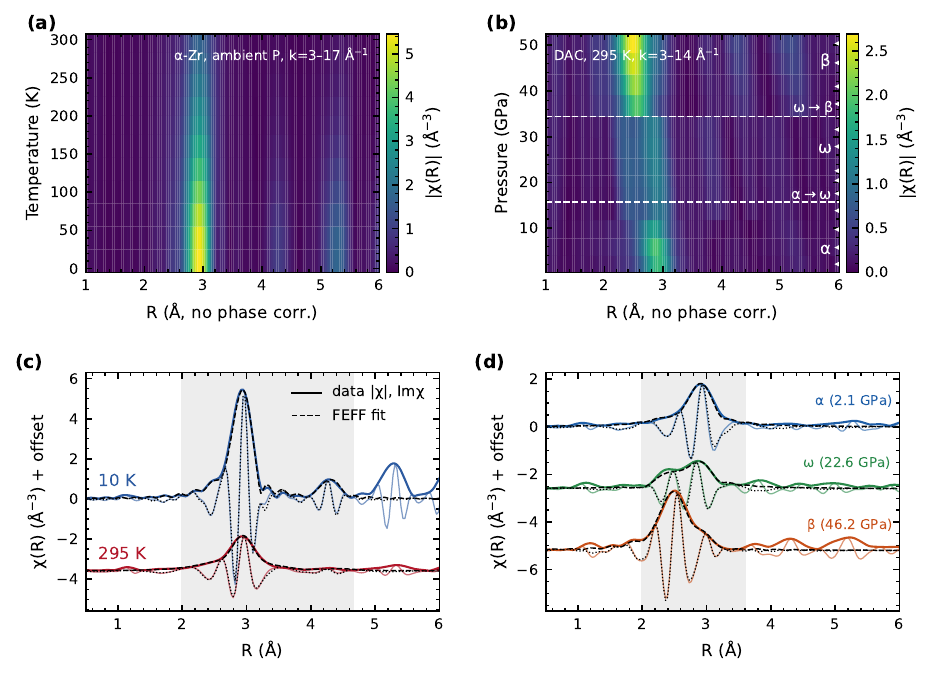}
\caption{(a,b) Heat maps of the Fourier-transform modulus $|\chi(R)|$ ($k^2$ weighted, not corrected for phase shift) versus (a) temperature at ambient pressure and (b) pressure at 295~K. Dashed lines in (b) mark the $\alpha\rightarrow\omega$ and $\omega\rightarrow\beta$ transitions observed here; triangles mark the measured pressures. (c,d) Examples of FEFF fits (dashed: $|\chi(R)|$; dotted: Im$\chi(R)$) for (c) 10 and 295~K and (d) one point of each high-pressure phase; grey bands are the fitting ranges.}
\label{fig:spectra}
\end{figure*}

Figure~\ref{fig:spectra} displays $|\chi(R)|$ as heat maps. With temperature [Fig.~\ref{fig:spectra}(a)], the first-shell peak loses two thirds of its amplitude between 10 and 295~K without changing shape. With pressure [Fig.~\ref{fig:spectra}(b)], the line shape changes abruptly twice. Between 9.7 and 17.6~GPa, the single hcp peak at 2.9~\AA\ (uncorrected for phase) collapses into a broad, weaker feature characteristic of the split $\omega$ first shell [2.71, 2.93 and 3.08~\AA\ at 28~GPa, Table~S1]. Between 31.6 and 37.2~GPa, an intense, narrow bcc first-shell peak appears, shifted to shorter $R$. Linear combination analysis gives an $\omega$ fraction of 0.59 at 17.6~GPa and places the $\omega\rightarrow\beta$ transition between 31.6 and 37.2~GPa, consistent with XRD in Ne~\cite{Anzellini2020}. The point at 13.8~GPa cannot be described by any combination of $\alpha$ and $\omega$ spectra ($R=0.20$): it is an $\alpha$ spectrum whose amplitude is reduced by 25\%. The fits [Figs.~\ref{fig:spectra}(c,d)] reach $R$-factors of 0.011 (temperature series) and 0.023 (pressure series, local-$R$).

\subsection{Ambient pressure: Einstein behavior}
\begin{figure*}[t]
\includegraphics[width=0.92\textwidth]{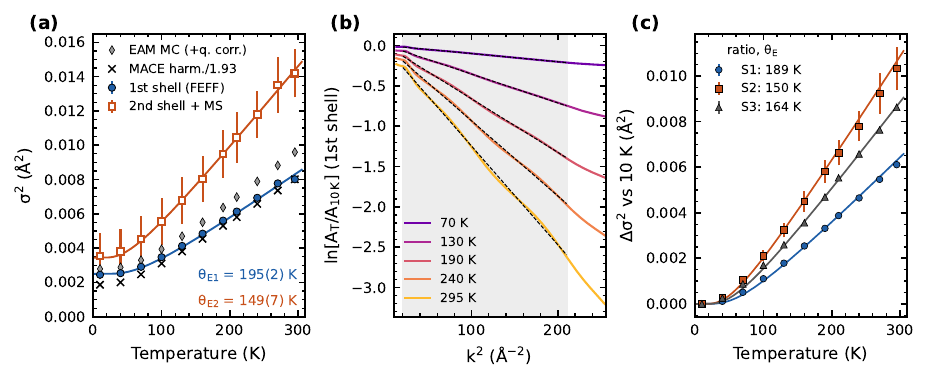}
\caption{Temperature dependence at ambient pressure. (a) $\sigma^2$ of the first shell (filled circles) and of the second shell with multiple-scattering paths (open squares) from the simultaneous FEFF fit; lines are correlated Einstein fits. Diamonds: EAM Monte Carlo with quantum correction; crosses: MACE-MPA-0 harmonic MSRD scaled by $\lambda=1/1.93$. (b) Ratio-method amplitude analysis of the first shell, $\ln(A_T/A_{10\,\mathrm{K}})$ versus $k^2$, with linear fits (dashed) over the shaded range. (c) $\Delta\sigma^2$ relative to 10~K from the ratio method for the first three shells, with Einstein fits.}
\label{fig:T}
\end{figure*}

Figure~\ref{fig:T}(a) plots $\sigma^2(T)$ for the first shell (the 6+6 neighbors at 3.18 and 3.23~\AA) and for the effective second shell. Both follow the correlated Einstein model with negligible static disorder [$\sigma^2_\mathrm{st}=-0.0002(2)$~\AA$^2$]: $\theta_{E1}=195(2)$~K and $\theta_{E2}=149(7)$~K, respectively, with a zero-point $\sigma_1^2=0.00245(27)$~\AA$^2$. The ratio method [Figs.~\ref{fig:T}(b,c)] is independent of FEFF amplitudes. It shows $\ln(A_T/A_{10\,\mathrm{K}})$ linear in $k^2$ up to $k=14.5$~\AA$^{-1}$ with vanishing intercepts, and gives $\theta_E=189(1)$, 150(1), and 164(1)~K for the first three shells, respectively. The 295~K reference foil lies on the extrapolation of the run 1 curves (Table~S2), which validates its use as the room-temperature anchor of the pressure series. The first-shell third cumulant increases from zero to $1.2(4)\times10^{-4}$~\AA$^3$ at 295~K, a weak anharmonicity typical of close-packed metals. The EAM potential reproduces the temperature dependence [$\theta_E^\mathrm{MC}=184$~K, diamonds in Fig.~\ref{fig:T}(a)], but overestimates $\sigma_1^2$ by 14--20\%. MACE-MPA-0 overestimates it by a factor 1.5--1.9 (frequencies $\approx$35\% too low), a manifestation of the systematic softening of universal potentials~\cite{Deng2025}. After a single rescaling $\lambda=1/1.93$, it describes the full temperature dependence [crosses in Fig.~\ref{fig:T}(a)]. We keep this $\lambda$ fixed when comparing with the pressure data.

\subsection{Pressure: local structure versus the average lattice}
Anchoring the geometry to the XRD EOS reveals where the local structure follows the lattice and where it does not [Figs.~\ref{fig:pd}(b) and \ref{fig:P}(c)]. At 2.1 and 5.8~GPa, the EXAFS volume coincides with the lattice volume ($|\delta R_\mathrm{loc}|<0.02\%$). In $\omega$ phase, the mean first-shell distance is 0.4--0.5\% shorter than the lattice value, and in $\beta$ phase 0.2\% longer. Offsets of this size are expected from the asymmetric (positively skewed) distance distribution, which EXAFS projects onto a shorter apparent distance~\cite{Fornasini2015}, and from the fixed axial ratios used in the models. In $\alpha$ phase, however, the local bond progressively decouples from the lattice: $\delta R_\mathrm{loc}=+0.52(11)\%$ at 9.7~GPa and $+2.30(16)\%$ at 13.8~GPa. In other words, at 13.8~GPa the lattice has contracted by 9\% in volume relative to 2.1~GPa, while the mean Zr--Zr bond has contracted by only 1\%. Forcing the lattice contraction (EOS-fixed fit) at 13.8~GPa requires $\sigma^2=0.017(2)$~\AA$^2$, twice the value at 2.1~GPa, and degrades the fit. The ratio method, which needs no structural model, confirms the anomaly. Relative to 2.1~GPa, it gives a $k$-independent amplitude loss $\ln N_s/N_r=-0.13$ (9.7~GPa) and $-0.15$ (13.8~GPa), compared with $+0.04$ at 5.8~GPa (Table~S3). A negative intercept is the signature of a distance distribution that is broader than Gaussian or multimodal. The distribution, thus, broadens before $\omega$ can be detected in the spectrum: at 13.8~GPa no $\omega$ component is found, whereas at 17.6~GPa the $\omega$ fraction is already 0.59.

\subsection{Pressure: bond stiffness and bond Gr\"uneisen parameters}
\begin{figure*}[t]
\includegraphics[width=0.92\textwidth]{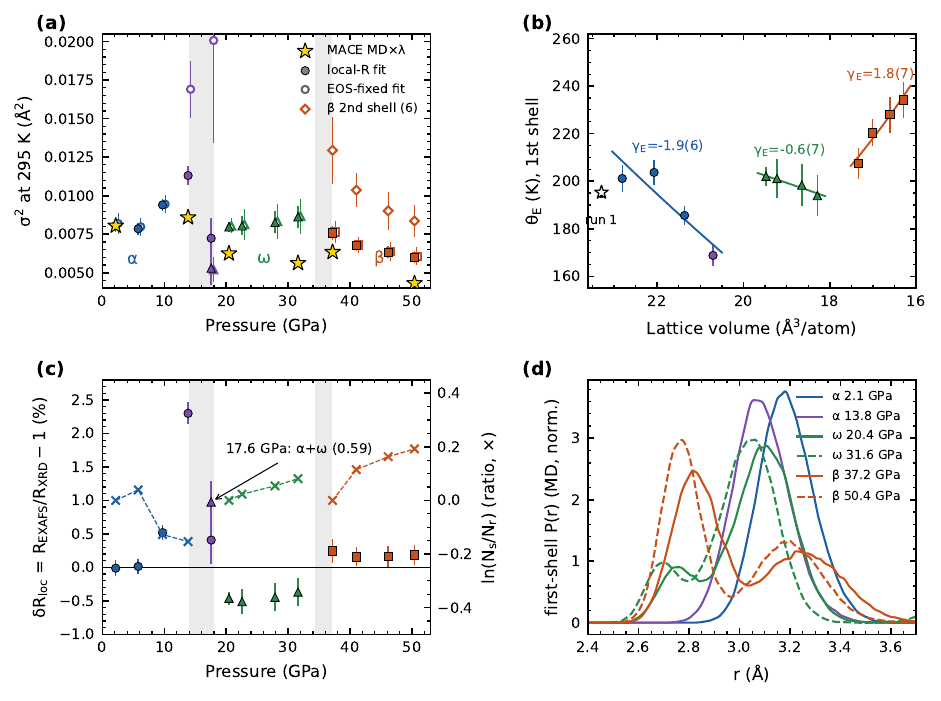}
\caption{\figfourcaption}
\label{fig:P}
\end{figure*}

Figure~\ref{fig:P}(a) exhibits $\sigma_1^2$ at 295~K across the sequence and Fig.~\ref{fig:P}(b) the corresponding Einstein temperatures as a function of the lattice volume. The two fit variants agree everywhere except at 13.8~GPa and for the $\alpha$ component at 17.6~GPa. At 2.1~GPa, $\theta_E=201(5)$~K, in agreement with the ambient-pressure value of 195~K. Each phase behaves differently:

\emph{$\alpha$-Zr.} $\theta_E$ is constant from 2 to 6~GPa (201 and 204~K) and then \emph{decreases} to 186(4)~K at 9.7~GPa and 169(5)~K at 13.8~GPa. The resulting bond Gr\"uneisen parameter is negative, $\gamma_E=-1.9(6)$ (2.1--13.8~GPa), whereas the thermodynamic (Slater) estimate from the EOS is $+1.3$. Bonds that soften under compression are the dynamical counterpart of the structural precursor described above.

\emph{$\omega$-Zr.} $\theta_E$ decreases slightly from 202(4) to 194(8)~K between 20.4 and 31.6~GPa, $\gamma_E=-0.6(7)$, against a Slater value of $+2.1$. The ratio method gives the same trend [$\Delta\sigma^2=+0.6(3)\times10^{-3}$~\AA$^2$ from 20.4 to 31.6~GPa]. Over a 6\% volume reduction, the $\omega$ bonds, therefore, do not stiffen.

\emph{$\beta$-Zr.} The bcc phase behaves as a normal, strongly anharmonic solid: $\theta_E$ increases from 208(7) to 234(8)~K between 37.2 and 50.4~GPa, $\gamma_E=+1.8(7)$. The six next-nearest neighbors have a much larger $\sigma^2$ [0.0129(22)~\AA$^2$ at 37~GPa, 1.7 times that of the eight nearest neighbors] that decreases even faster ($\gamma\approx3.5$). A large and rapidly decreasing second-shell MSRD is the local signature of the soft $\langle110\rangle$ shear and of the anharmonic stabilization of bcc Zr~\cite{Hellman2011,Anzellini2020}, which pressure progressively suppresses.

\subsection{Atomistic simulations}
\mdresultsparagraph

\section{Discussion}
The three phases thus have distinct bond-level fingerprints that are invisible in the volume data, where all three EOS are smooth [Fig.~\ref{fig:pd}(b)].

The most striking result concerns metastable $\alpha$. Under hydrostatic compression $\alpha$-Zr persists far beyond its equilibrium stability limit of $\approx$2--3~GPa~\cite{Zhang2005}, until the martensitic transformation is triggered at 11--20~GPa depending on conditions~\cite{Dewaele2016,Anzellini2020}. Our data show that this overpressurized regime is not dynamically uniform. Above $\approx$6~GPa, the bond stiffness decreases, and at 13.8~GPa the local structure departs from the average lattice: the mean bond is longer, the distribution broader than Gaussian, and the amplitude reduced, while diffraction still sees a single hcp lattice following its EOS~\cite{Anzellini2020}. The simplest interpretation is the growth of nanoscale regions displaced along the $\alpha\rightarrow\omega$ transformation path (pre-transformation shuffles and shear fluctuations), too small or too disordered to give $\omega$ Bragg peaks or an $\omega$-like EXAFS component. This picture agrees with the softening of the zone-boundary acoustic modes and the incipient shear instability predicted by MACE-MPA-0 at the same volume, and with the observation that the transformation, once started, completes within milliseconds~\cite{Dewaele2016}. A precursor of this kind should depend on deviatoric stress and on purity, which could explain the wide scatter of reported onset pressures.

In $\omega$-Zr phase, a bond Einstein temperature that does not increase with density contrasts with the large thermodynamic Gr\"uneisen parameter implied by its EOS ($K_0'=4.45$). The $\omega\rightarrow\beta$ transformation proceeds by the reverse of the $\omega$ collapse, i.e., a displacement of the 2d atoms along $c$ that is the zone-boundary $L$(2/3,2/3,2/3) longitudinal mode of bcc~\cite{Sikka1982}. A softening of the corresponding modes on approaching 35~GPa would counteract the normal stiffening and produce a nearly constant $\theta_E$, as observed. In $\beta$-Zr phase, finally, the first and especially the second shell stiffen rapidly. This is the expected local response of a phase stabilized by anharmonicity, in which compression progressively raises the soft shear modes, as predicted by temperature-dependent effective potential calculations~\cite{Anzellini2020}.

\section{Conclusions}
Temperature- and pressure-dependent EXAFS of Zr, anchored to the X-ray equation of state, provides a bond-resolved view of the $\alpha\rightarrow\omega\rightarrow\beta$ sequence. The Zr--Zr bonds of $\alpha$-Zr behave as an Einstein oscillator with $\theta_E=195$~K at ambient pressure. They soften under compression above 6~GPa, and decouple from the average lattice at 13.8~GPa, before $\omega$ is detected: a local precursor of the martensitic transformation. The $\omega$ phase has an anomalously pressure-independent bond stiffness, and the $\beta$ phase a strongly anharmonic second shell that stiffens rapidly with pressure. An embedded-atom potential cannot describe the high-pressure phases, whereas a universal machine-learned potential, after correction of its systematic phonon softening, reproduces the phase stability and the magnitude of $\sigma^2$, and captures the sign of the $\alpha$ softening; the size of the $\alpha$ precursor and the $\omega$ anomaly remain beyond its reach, pointing to heterogeneous and transition-specific effects. Combining EXAFS dynamics with the EOS in this way is applicable to the martensitic transitions of the other group-IV metals.

\begin{acknowledgments}
We acknowledge the European Synchrotron Radiation Facility (ESRF) for provision of beamtime at BM23 (proposal n. MA5258 and IHHC3791) and thank BM23 technical staff for assistance. We also are grateful to J. Jacobs for his assistance during DAC preparation (High-Pressure laboratory).
\end{acknowledgments}

\bibliography{refs}

@article{Anzellini2020,author={Anzellini, Simone and Bottin, Fran\c{c}ois and Bouchet, Johann and Dewaele, Agn\`es},title={Phase transitions and equation of state of zirconium under high pressure},journal={Phys. Rev. B},volume={102},pages={184105},year={2020},doi={10.1103/PhysRevB.102.184105}}

@article{Dewaele2016,author={Dewaele, A. and Andr\'e, R. and Occelli, F. and Mathon, O. and Pascarelli, S. and Irifune, T. and Loubeyre, P.},title={The $\alpha\rightarrow\omega$ phase transformation in zirconium followed with ms-scale time-resolved {X}-ray absorption spectroscopy},journal={High Press. Res.},volume={36},pages={237--249},year={2016},doi={10.1080/08957959.2016.1199692}}

@article{Mathon2015,author={Mathon, O. and Beteva, A. and Borrel, J. and Bugnazet, D. and Gatla, S. and Hino, R. and Kantor, I. and Mairs, T. and Munoz, M. and Pasternak, S. and Perrin, F. and Pascarelli, S.},title={The time-resolved and extreme conditions {XAS} ({TEXAS}) facility at the {European Synchrotron Radiation Facility}: the general-purpose {EXAFS} bending-magnet beamline {BM23}},journal={J. Synchrotron Rad.},volume={22},pages={1548--1554},year={2015},doi={10.1107/S1600577515017786}}

@article{Newville2013,author={Newville, Matthew},title={Larch: An analysis package for {XAFS} and related spectroscopies},journal={J. Phys.: Conf. Ser.},volume={430},pages={012007},year={2013},doi={10.1088/1742-6596/430/1/012007}}

@article{Rehr2000,author={Rehr, J. J. and Albers, R. C.},title={Theoretical approaches to x-ray absorption fine structure},journal={Rev. Mod. Phys.},volume={72},pages={621--654},year={2000},doi={10.1103/RevModPhys.72.621}}

@article{Ankudinov1998,author={Ankudinov, A. L. and Ravel, B. and Rehr, J. J. and Conradson, S. D.},title={Real-space multiple-scattering calculation and interpretation of x-ray-absorption near-edge structure},journal={Phys. Rev. B},volume={58},pages={7565--7576},year={1998},doi={10.1103/PhysRevB.58.7565}}

@article{Dalba1997,author={Dalba, G. and Fornasini, P.},title={{EXAFS} {Debye--Waller} factor and thermal vibrations of crystals},journal={J. Synchrotron Rad.},volume={4},pages={243--255},year={1997},doi={10.1107/S0909049597006900}}

@article{Fornasini2015,author={Fornasini, P. and Grisenti, R.},title={On {EXAFS} {Debye--Waller} factor and recent advances},journal={J. Synchrotron Rad.},volume={22},pages={1242--1257},year={2015},doi={10.1107/S1600577515010759}}

@article{Vinet1987,author={Vinet, Pascal and Smith, John R. and Ferrante, John and Rose, James H.},title={Compressibility of solids},journal={J. Geophys. Res.},volume={92},pages={9319--9325},year={1987},doi={10.1029/JB092iB09p09319}}

@article{Mendelev2007,author={Mendelev, M. I. and Ackland, G. J.},title={Development of an interatomic potential for the simulation of phase transformations in zirconium},journal={Philos. Mag. Lett.},volume={87},pages={349--359},year={2007},doi={10.1080/09500830701191393}}

@article{Togo2015,author={Togo, Atsushi and Tanaka, Isao},title={First principles phonon calculations in materials science},journal={Scr. Mater.},volume={108},pages={1--5},year={2015},doi={10.1016/j.scriptamat.2015.07.021}}

@article{Deng2025,author={Deng, Bowen and Choi, Yunyeong and Zhong, Peichen and Riebesell, Janosh and Anand, Shashwat and Li, Zhuohan and Jun, KyuJung and Persson, Kristin A. and Ceder, Gerbrand},title={Systematic softening in universal machine learning interatomic potentials},journal={npj Comput. Mater.},volume={11},pages={9},year={2025},doi={10.1038/s41524-024-01500-6}}

@misc{Batatia2023,author={Batatia, Ilyes and others},title={A foundation model for atomistic materials chemistry},year={2023},note={arXiv:2401.00096}}

@inproceedings{Batatia2022,author={Batatia, Ilyes and Kov\'acs, D\'avid P. and Simm, Gregor N. C. and Ortner, Christoph and Cs\'anyi, G\'abor},title={{MACE}: Higher order equivariant message passing neural networks for fast and accurate force fields},booktitle={Advances in Neural Information Processing Systems},volume={35},year={2022},note={arXiv:2206.07697}}

@article{Irifune2003,author={Irifune, Tetsuo and Kurio, Ayako and Sakamoto, Shizue and Inoue, Toru and Sumiya, Hitoshi},title={Ultrahard polycrystalline diamond from graphite},journal={Nature},volume={421},pages={599--600},year={2003},doi={10.1038/421599b}}

@article{Klotz2009,author={Klotz, S. and Chervin, J.-C. and Munsch, P. and Le Marchand, G.},title={Hydrostatic limits of 11 pressure transmitting media},journal={J. Phys. D: Appl. Phys.},volume={42},pages={075413},year={2009},doi={10.1088/0022-3727/42/7/075413}}

@article{Sikka1982,author={Sikka, S. K. and Vohra, Y. K. and Chidambaram, R.},title={Omega phase in materials},journal={Prog. Mater. Sci.},volume={27},pages={245--310},year={1982},doi={10.1016/0079-6425(82)90002-0}}

@article{Hellman2011,author={Hellman, Olle and Abrikosov, I. A. and Simak, S. I.},title={Lattice dynamics of anharmonic solids from first principles},journal={Phys. Rev. B},volume={84},pages={180301(R)},year={2011},doi={10.1103/PhysRevB.84.180301}}

@article{Zhang2005,author={Zhang, Jianzhong and Zhao, Yusheng and Pantea, Cristian and Qian, Jiang and Daemen, Luke L. and Rigg, Paulo A. and Hixson, Robert S. and Greeff, Carl W. and Gray III, George T. and Yang, Yanping and Wang, Liping and Wang, Yanbin and Uchida, Takeyuki},title={Experimental constraints on the phase diagram of elemental zirconium},journal={J. Phys. Chem. Solids},volume={66},pages={1213--1219},year={2005},doi={10.1016/j.jpcs.2005.03.004}}

@article{Xia1990,author={Xia, Hui and Duclos, Steven J. and Ruoff, Arthur L. and Vohra, Yogesh K.},title={New high-pressure phase transition in zirconium metal},journal={Phys. Rev. Lett.},volume={64},pages={204},year={1990},doi={10.1103/PhysRevLett.64.204}}

@article{Akahama1991,author={Akahama, Yuichi and Kobayashi, Mitsuko and Kawamura, Haruki},title={High-pressure {X}-ray diffraction study on electronic s-d transition in zirconium},journal={J. Phys. Soc. Jpn.},volume={60},pages={3211--3214},year={1991},doi={10.1143/JPSJ.60.3211}}

@article{Letoullec1988,author={Letoullec, R. and Pinceaux, J. P. and Loubeyre, P.},title={The membrane diamond anvil cell: a new device for generating continuous pressure and temperature variations},journal={High Press. Res.},volume={1},pages={77--90},year={1988},doi={10.1080/08957958808202482}}

@article{Mao1986,author={Mao, H. K. and Xu, J. and Bell, P. M.},title={Calibration of the ruby pressure gauge to 800 kbar under quasi-hydrostatic conditions},journal={J. Geophys. Res.},volume={91},pages={4673--4676},year={1986},doi={10.1029/JB091iB05p04673}}

@misc{SM,note={See Supplemental Material at [URL will be inserted by publisher] for experimental details, data reduction, FEFF models, ratio-method calibration, tables of all fitted parameters, and simulation details.}}

@article{Rosa2024,author={Rosa, A. D. and Garbarino, G. and Rodrigues, J. E. and Mijit, E. and Jacobs, J. and Bugnazet, D. and Pasternak, S. and Berruyer, G. and Moyne, A. and Clavel, C. and Perrin, F. and Anzellini, S. and Meneghini, C. and Occelli, F. and Zhan, X. and Ishimatsu, N. and Sakai, T. and Boccato, S. and Torchio, R. and Hernandez, J.-A. and Heath, C. J. S. and Dominijanni, S. and Morard, G. and Antonangeli, D. and Petitdemange, S. and Wehinger, B. and Mezouar, M. and Kovalskii, G. and Morgenroth, W. and Wilke, M. and Di Cicco, A. and Bouhifd, M. A. and Irifune, T. and Lomachenko, K. A. and Mathon, O.},title={New opportunities for high pressure {X}-ray absorption spectroscopy at {ID24-DCM} and {BM23} with the {Extremely Brilliant Source} of the {ESRF}},journal={High Press. Res.},volume={44},number={3},pages={248--276},year={2024},doi={10.1080/08957959.2024.2364281}}

\end{document}